\documentclass[lettersize,journal]{IEEEtran}
\usepackage{amsmath,amsfonts}
\usepackage{algorithmic}
\usepackage{algorithm}
\usepackage{array}
\usepackage[caption=false,font=footnotesize,labelfont=sf,textfont=sf]{subfig}
\usepackage{textcomp}
\usepackage{stfloats}
\usepackage{url}
\usepackage[hidelinks]{hyperref}
\usepackage{xurl}
\usepackage{verbatim}
\usepackage{graphicx}
\usepackage{cite}
\usepackage[table]{xcolor}
\usepackage{booktabs}
\usepackage[normalem]{ulem}
\usepackage{multirow}
\usepackage{enumitem}
\usepackage[skins]{tcolorbox}
\usepackage{listings}
\definecolor{llm}{HTML}{D55E00}
\definecolor{pin}{HTML}{0072B2}
\lstdefinelanguage{systemprompt}{
    basicstyle=\fontfamily{zi4}\selectfont\scriptsize,
    breaklines=true,
    breakatwhitespace=true,
    breakindent=0pt,
    columns=fullflexible,
    keepspaces=true,
    aboveskip=0pt,
    belowskip=0pt,
    literate={-}{{-}}1,
}
\newcommand{\pinput}[1]{\textcolor{pin}{\{#1\}}}
\newcommand{\pnode}[1]{\textcolor{llm}{#1}}
\newcommand{\pvar}[1]{\textcolor{pin}{#1}}
\newlist{tabitemize}{itemize}{1}
\setlist[tabitemize]{leftmargin=1.1em, labelsep=0.4em, nosep, label=\textbullet, before=\vspace{-5pt}}

\def\BibTeX{{\rm B\kern-.05em{\sc i\kern-.025em b}\kern-.08em
    T\kern-.1667em\lower.7ex\hbox{E}\kern-.125emX}}
\makeatletter
\def\subsubsection{\@startsection{subsubsection}{3}{1.25\parindent}{0.1ex plus 0.1ex minus 0.1ex}%
{0.1ex}{\normalfont\normalsize\itshape}}%
\makeatother

\begin{document}

\title{Collaborative Autonomy under Limited Communication: Planning, Reasoning, and Multi-Agent Coordination}

\author{Liangqi Yuan,~\IEEEmembership{Graduate Student Member,~IEEE,}
    Jonah McFadden,
    Stanislav Ponomarev,
    and Christopher G. Brinton,~\IEEEmembership{Senior Member,~IEEE}

\thanks{L. Yuan, J. McFadden, and C. G. Brinton are with Purdue University, IN, USA. E-mail: \{liangqiy, jdmcfadd, cgb\}@purdue.edu.}
\thanks{S. Ponomarev is with RTX BBN Technologies, MA, USA. E-mail: stanislav.ponomarev@rtx.com.}}

\maketitle

\begin{abstract}
Teams of unmanned aerial vehicles (UAVs), ground robots, and autonomous vehicles increasingly undertake missions that no single agent can complete. Such teams traditionally follow plans built within expert-defined constraints and rely on communication to stay coordinated. In remote or disaster-stricken areas, however, link outages are common, and because the mission cannot wait, each agent must act without knowledge of the current tasks and findings of its teammates. Large language models (LLMs) can reason about much of this missing information, yet physical actions (e.g., a UAV entering restricted airspace) are irreversible and must satisfy the constraints before execution. This paper examines collaborative autonomy under limited communication through three capabilities: (i) planning within the constraints, (ii) reasoning about missing information, and (iii) coordination across link outages. We propose SPARTAN (Shared Planning And Reasoning for Teams Across Networks), in which an LLM reasons about teammates' tasks and the environment to fill in the missing information, while a hierarchical task planner keeps every action within the constraints. Agents coordinate through task-level messages of only a few tens of bits, and LLM reasoning takes their place during link outages, making communication and reasoning interchangeable sources of knowledge for each agent. In a multi-UAV search-and-rescue case study, SPARTAN is 2.7$\times$ faster than a task planner without links and sends 30.1$\times$ less data than an LLM agent. Finally, we outline future research directions in adapting beyond expert knowledge and scaling collaborative autonomy across space and time.
\end{abstract}

\section{Introduction}
\label{sec:intro}

Multi-agent coordination has attracted growing attention in autonomous systems, as time-critical missions such as search and rescue and wildfire monitoring require wide-area coverage that exceeds the capability of any single agent, whether an unmanned aerial vehicle (UAV), a ground robot, or an autonomous vehicle~\cite{zhu2024self, cao2024computational}. Through collaboration, a team of such agents can search different parts of the mission area in parallel, relay messages for teammates that are out of range, and take over the tasks of a member that runs low on battery or is lost. Such teams have traditionally rested on two foundations, namely plans built within expert-defined constraints and communication among agents. The plans specify the assignment and sequencing of tasks for each agent, while keeping every action within constraints (e.g., traffic or airspace regulations, safety distances from people, hardware limits, and weather risk). Communication keeps each agent informed of the current tasks and findings of its teammates, so that the plans can adapt as the mission unfolds. Collaboration therefore depends as much on the information that flows between agents as on the plans that govern each of them.

Limited communication affects these two foundations in opposite ways, since the constraints remain essential while the information carried by communication becomes unavailable. The constraints stay essential because physical actions are irreversible, and for a UAV, a single wrong action, such as entering restricted airspace or running out of battery, can end in a collision with crewed aircraft or a crash in a populated area. The information is lost because terrain, distance, and interference cause link outages that leave each agent unaware of its teammates' tasks and findings~\cite{zhou2023racer}, and since a UAV consumes its limited flight time even while hovering, it cannot wait to be reconnected and must keep deciding without that information. Large language models (LLMs) offer a way to reason about this missing information, using common sense and mission context written in natural language to judge the most likely tasks of silent teammates~\cite{yuan2026theory} and the most likely locations of missing people. LLMs, however, give no assurance that the actions they propose satisfy the constraints. Prior studies on drone navigation show LLM planners producing plans that violate stated constraints, more often as the commands grow more complex~\cite{wu2025selp}, and analyses of LLM planning find that LLMs can neither reliably produce executable plans nor verify such plans on their own~\cite{kambhampati2024position}, which matters all the more as LLMs move from natural language to autonomous UAV flight~\cite{yuan2026next}. A team under limited communication therefore needs planning that keeps every action within the constraints, together with LLM reasoning about the missing information.

\begin{figure*}[t]
    \centering
    \includegraphics[width=\linewidth]{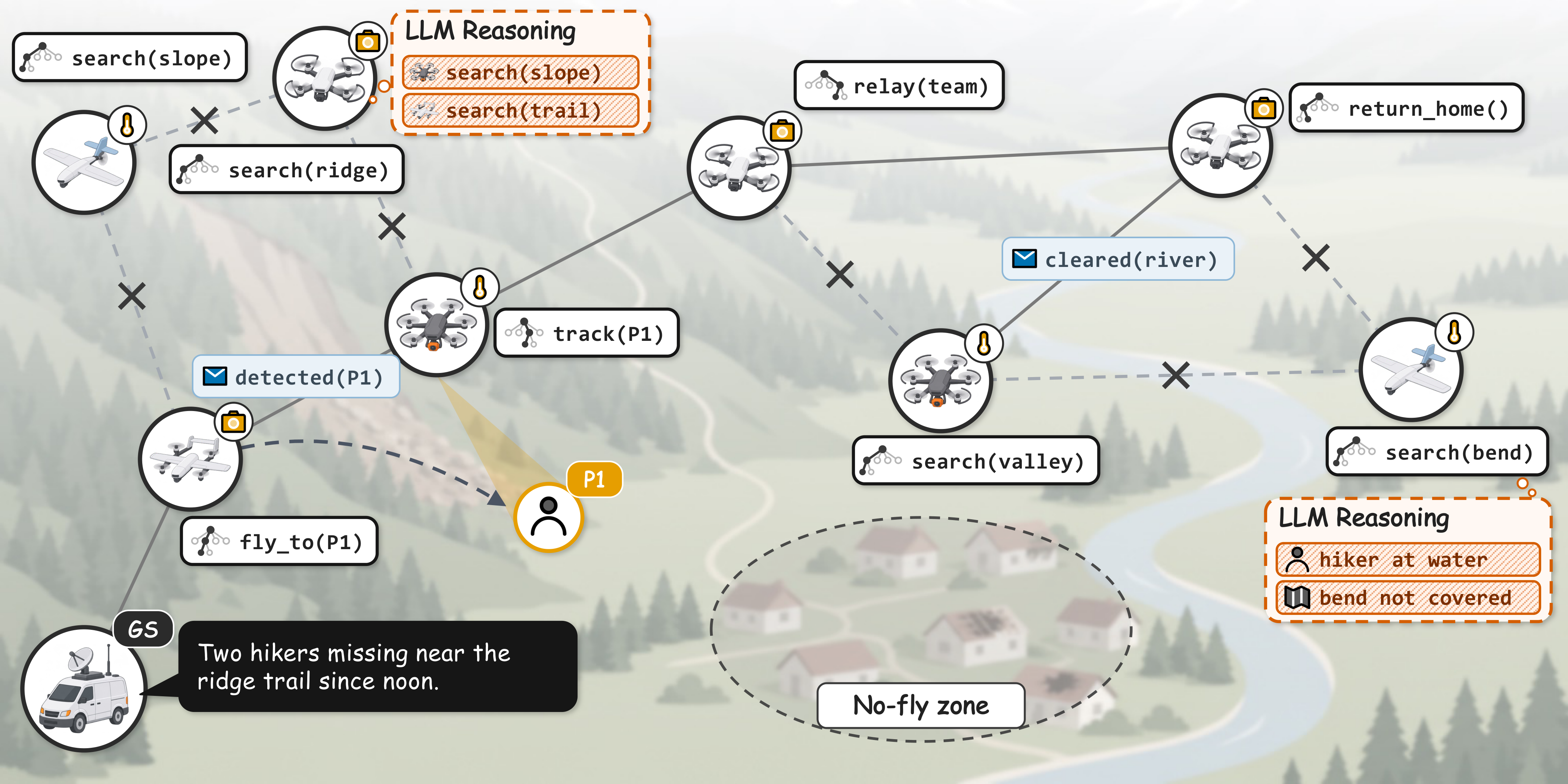}
    \vspace{-10pt}
    \caption{\textbf{Collaborative autonomy under limited communication in a search-and-rescue mission.} Each UAV acts on its own task tree, exchanges short messages with the teammates it can reach, and uses LLM reasoning to fill in missing information about teammates and the environment.}
    \label{fig:overview}
\end{figure*}

This paper focuses on \textbf{collaborative autonomy under limited communication}, the capacity of a team to keep pursuing a shared mission within its constraints when the links between its agents are intermittent. We pursue it through three capabilities, each with a distinct role. \emph{Planning} selects and orders the tasks and actions of each agent, and it is performed by a hierarchical task planner whose task tree encodes the constraints, so every action is checked against the constraints before it is executed. \emph{Reasoning} fills in missing information about teammates' tasks and the environment, and it is performed by an LLM that only narrows the planner's choice among actions the constraints already permit. \emph{Coordination} keeps the team consistent through short messages defined by the shared task tree, with LLM reasoning taking their place during link outages, as Fig.~\ref{fig:overview} illustrates for a search-and-rescue mission. Planning, reasoning, and coordination come together in a single decision process, in which the LLM of each agent reasons about the ongoing tasks of silent teammates, so that the team can still divide its work without exchanging messages, while the planner keeps every action within the constraints.

The remainder of this paper is organized around four contributions. We characterize collaborative autonomy under limited communication, covering the autonomy of individual agents within expert-defined constraints, their collaboration within a team, and the effect of link outages on that collaboration (Sec.~\ref{sec:landscape}). Building on this, we propose SPARTAN (Shared Planning And Reasoning for Teams Across Networks), in which a hierarchical task planner decides every action within the constraints encoded in a task tree, messages and LLM reasoning fill the blanks of that tree, and coordination continues across link outages (Sec.~\ref{sec:method}). We then evaluate SPARTAN in a case study of multi-UAV search and rescue against a task planner and an LLM agent (Sec.~\ref{sec:case_study}). Finally, we outline future research directions in adapting beyond expert knowledge and scaling collaborative autonomy across space and time (Sec.~\ref{sec:future}).

\section{The Landscape of Collaborative Autonomy}
\label{sec:landscape}

Fig.~\ref{fig:overview} depicts a typical autonomous mission, in which the operator at the ground station (GS) reports two hikers missing near a ridge trail and leaves the team of UAVs to divide the searching, the confirmation of detections, and the relaying of messages among themselves. The mission brings out three aspects of collaborative autonomy.

\textbf{Irreversible Actions within Constraints.} Every action of a UAV takes effect in the physical world and cannot be taken back, so a single violation can endanger people on the ground or in crewed aircraft, and a UAV cannot learn by trial and error. Each action must satisfy several constraints at once, and an action that is permitted now may no longer be permitted a few minutes later as the state of the UAV changes. The UAV flying to P1 in Fig.~\ref{fig:overview}, for instance, must stay below the altitude limit, keep out of the no-fly zone over the village, hold its own altitude band to keep clear of teammates, and keep enough battery to return home. Teams have traditionally relied on plans that domain experts write before launch in the style of operating procedures, breaking a mission into tasks such as searching an area and each task into actions such as flying to a waypoint, as in hierarchical task network planning~\cite{meneguzzi2026hierarchical}, so that each UAV checks every action against the constraints before executing it. Such plans make each UAV dependable on its own, yet they do not cover the interplay between its actions and those of its teammates.

\begin{figure*}[t]
    \centering
    \includegraphics[width=\linewidth]{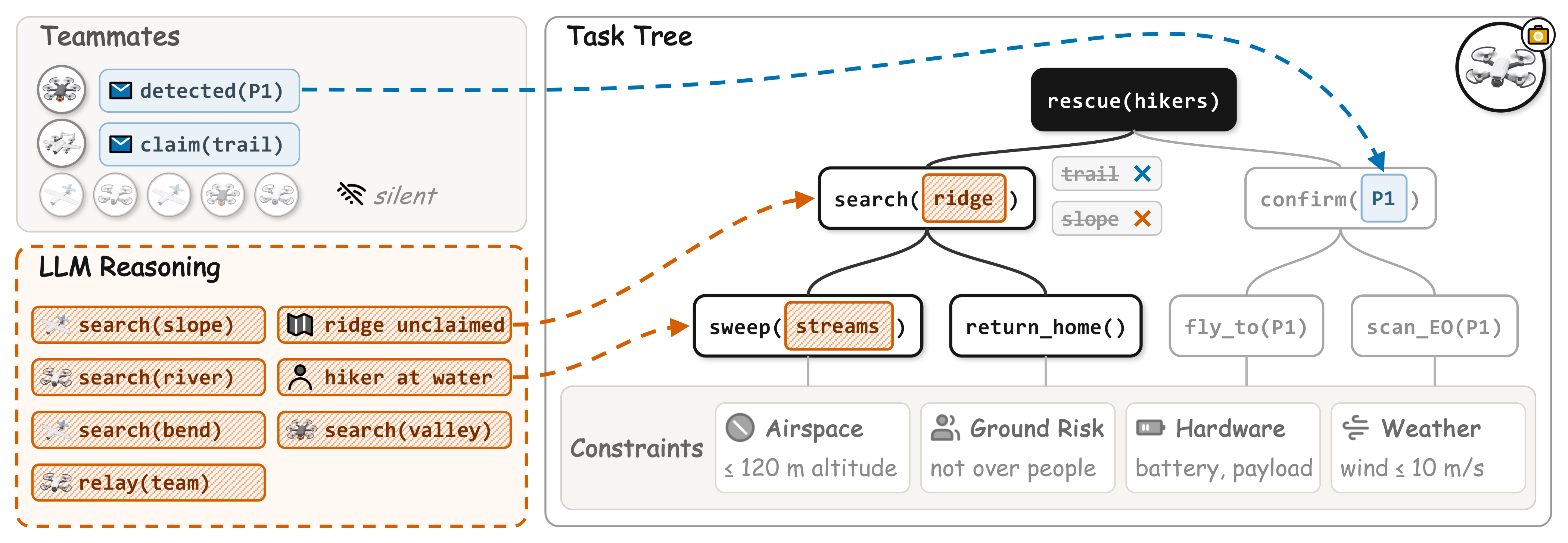}
    \vspace{-10pt}
    \caption{\textbf{LLM reasoning within hierarchical task planning.} Messages from reachable teammates and LLM reasoning about silent teammates and the environment fill the blanks in the task tree of the UAV, whose actions all satisfy the constraints. Dashed arrows mark the blanks that each source fills, and crosses mark the options that it sets aside, in blue for messages and orange for LLM reasoning. The dark branch is the plan of this UAV, and the gray branch holds a task that it leaves to its teammates.}
    \label{fig:methodology}
\end{figure*}

\textbf{Collaboration within a Team.} In a team, the value of each action of a UAV depends on the actions of its teammates. Searching an area that a teammate has already covered wastes flight time, and two UAVs that respond to the same detection leave another task unattended. Some tasks only pay off together, as in Fig.~\ref{fig:overview}, where one UAV keeps tracking P1, while a teammate flies there to confirm it, and a third holds its position to relay messages for the team. A team therefore divides the tasks of a mission among its UAVs, a problem known as task allocation~\cite{cao2024computational}, and keeps this division consistent through messages such as \texttt{detected(P1)} and \texttt{cleared(river)}. Finishing the mission early also takes judgment about the likely locations of missing people, which no teammate can report. In centralized coordination, the GS collects all messages and assigns each UAV its next task, whereas in decentralized coordination, the UAVs exchange messages directly, relaying them over several hops, and agree on the division among themselves. Both forms keep the division consistent through messages, which flow only while the links between UAVs are up.

\textbf{Collaboration under Limited Communication.} A UAV whose links fail as the team spreads over the mission area still holds its plan and its constraints, but its knowledge of the team is limited to its last messages, which no longer match the tasks of its teammates. Current practice offers a few responses to a link outage, each of which sacrifices part of the benefit of teamwork. The default lost-link behavior of an autopilot is to hover, land, or return home, while continuing the original plan misses every reassignment made since the link was lost. Decentralized methods designed for unreliable links divide the area through brief pairwise contacts~\cite{zhou2023racer} or coordinate their flight by sensing nearby teammates instead of exchanging messages~\cite{horyna2024fast}, yet neither uses the context of the mission to judge the current tasks of silent teammates. Recent LLM-based agents coordinate through natural-language dialogue~\cite{mandi2024roco, zhang2024building}, but they let the LLM decide each action and assume that every message reaches its recipients, whereas combinations of LLMs with hierarchical task planners so far fill gaps in the plan of a single agent~\cite{munoz2025chathtn}. A team under limited communication thus stays collaborative only as far as each UAV can reason on its own about the likely tasks of its silent teammates, act on that reasoning within the constraints, and revise it as soon as messages arrive again.

\section{Toward LLM Reasoning within Hierarchical Task Planning}
\label{sec:method}

SPARTAN organizes every decision of a UAV around a task tree that the whole team shares, and Fig.~\ref{fig:methodology} depicts one such decision of a UAV. The task tree is constructed before launch from domain knowledge and constraints (bottom right), whereas its blanks hold knowledge that becomes available only during the mission. Two sources fill these blanks in flight, namely messages from the teammates within reach (top left) and LLM reasoning about the remaining teammates and the environment (bottom left), and each source either fills a blank (dashed arrows) or sets an option aside (crossed options). Each time an action ends or a message arrives, the UAV writes its latest messages and beliefs into the blanks, a hierarchical task planner searches the tree for a sequence of actions that satisfies the constraints, and the UAV starts the first action of that sequence. The task tree serves as the common language of the team, since plans, beliefs, and messages are all written as tasks of the same tree.

\subsection{Task Tree Construction}
\label{sec:method_tree}

\textbf{Domain Knowledge and Constraints.} Fig.~\ref{fig:methodology} (right) shows a task tree, a hierarchy of parameterized tasks into which experts distill the domain knowledge of operating procedures. Starting from the mission at the root, the experts decompose each task into an ordered sequence of subtasks until every branch ends in an action that the UAV executes directly, such as \texttt{fly\_to(P1)}. Constraints enter the tree at these actions, each of which carries conditions on the state of the UAV, such as a maximum altitude or a battery reserve for the flight home, together with its effect on that state. The planner expands the tree from the root and admits an action only if its conditions hold in the state left by the actions before it. The decompositions also give the planner foresight beyond the next action, since a search enters the plan only if the battery also covers the return home that closes it. Satisfaction of the constraints on the state of the UAV thus becomes a property of every plan, established before execution rather than tested in flight.

\textbf{Knowledge during Flight.} Fig.~\ref{fig:methodology} (right) also shades the parameters that the experts cannot fix before launch, such as the area to search, and leaves them as blanks to be filled during the mission. Their best values depend on knowledge that arises only in flight (i.e., the tasks and findings of teammates and the state of the environment, including the probable whereabouts of missing people). The constraints narrow each blank to a set of permitted options but rarely to a single one, and these options differ widely in value, since an area may already be covered by a teammate or may be unlikely to hold anyone. Knowledge gathered in flight lets the planner choose the most useful of the permitted options rather than any option that satisfies the constraints. The duration of the mission therefore depends on the knowledge that fills the blanks of the tree.

\begin{figure*}[t]
    \centering
    \includegraphics[width=\linewidth]{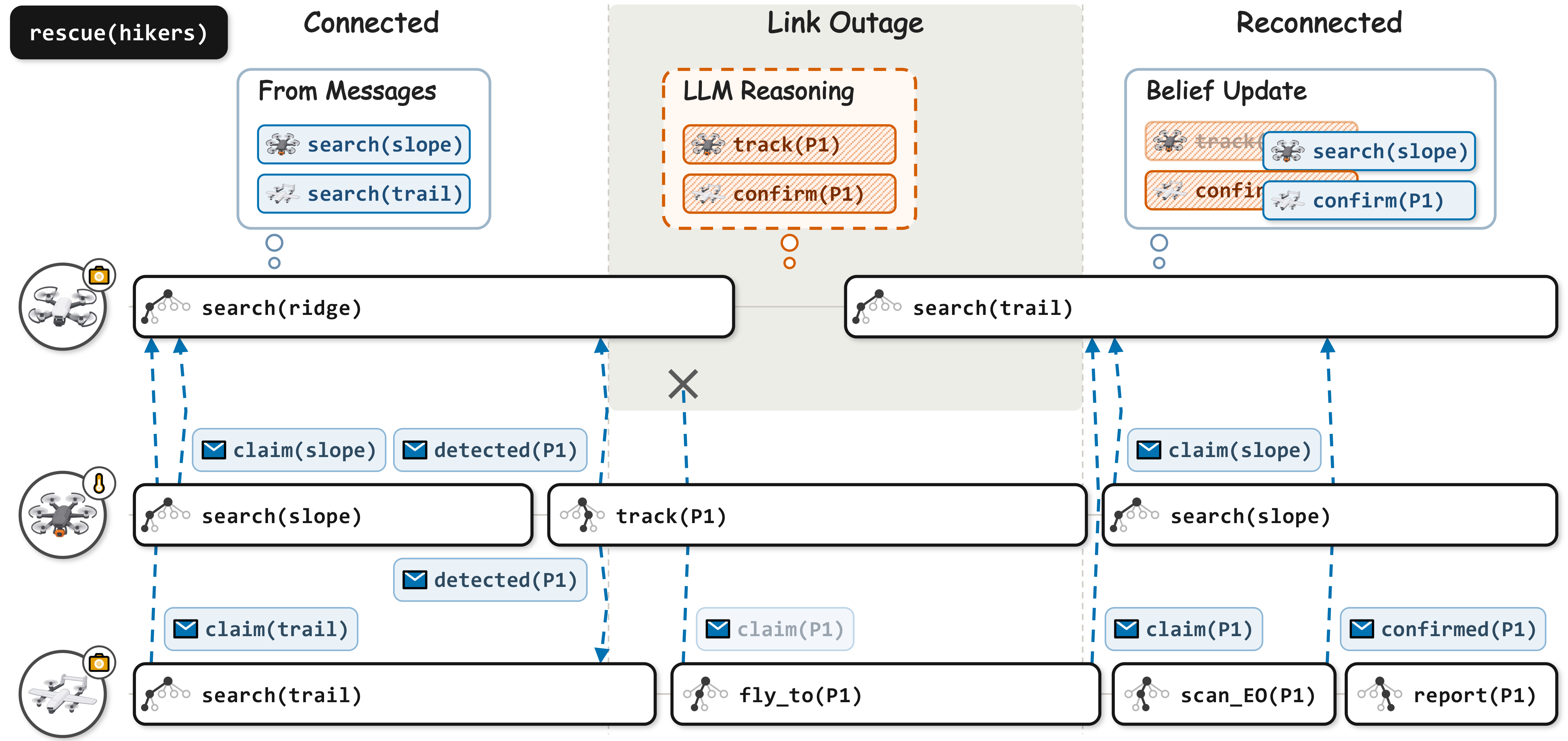}
    \vspace{-10pt}
    \caption{\textbf{Coordination of three UAVs across a link outage.} The UAV in the top row obtains its beliefs from messages while connected, from LLM reasoning during the outage, and from a belief update once reconnected. LLM reasoning lets the UAV take over the trail during the outage, and after reconnection, each message is laid over the belief that it confirms or corrects, with corrected beliefs struck through.}
    \label{fig:timeline}
\end{figure*}

\subsection{Knowledge Augmentation via Communication}
\label{sec:method_communication}

\textbf{Task-Level Messages over a Shared Codebook.} Fig.~\ref{fig:methodology} (top left) shows the latest messages from the two teammates within reach, each consisting only of a task name from the tree and its parameters. Every UAV carries a copy of the same task tree, which acts as a codebook that the team shares before launch, so a message as short as \texttt{claim(trail)} suffices to announce that a teammate has taken up the search of the trail. The receiving UAV writes each message into the matching blank of its own tree, where a claim removes the claimed option and a finding such as \texttt{detected(P1)} fills the blank of \texttt{confirm}, the task that verifies the detection. Serving as the knowledge base that semantic communication assumes at both ends of a link~\cite{lu2024semantics}, the shared task tree lets each message carry meaning rather than raw data in a payload of only a few tens of bits. Such messages fit into the brief periods in which a link is available and shift the bottleneck of coordination from data rate to connectivity. Messages this short also suit robust low-rate transmission modes, which extend the range of each link and thus reduce the outages caused by distance. Communication in this way fills the blanks that concern teammates with exact knowledge at a negligible cost in bandwidth.

\textbf{Event-Triggered Exchange of Claims and Findings.} Fig.~\ref{fig:timeline} (left) shows the first messages of the mission, in which two UAVs send their claims as they take up their searches. The task tree also determines when a message is needed, as a UAV sends a claim when it takes up a task and a finding when that finding creates a task for teammates. Each UAV also repeats its current claim and recent findings whenever a link is restored, so the volume of communication follows the progress of the mission rather than a fixed schedule. The UAV in the top row records the two claims as beliefs about its teammates, drawn above its row, and takes the ridge, which remains unclaimed. UAVs that claim the same task at the same moment resolve the conflict through a priority rule shared by the team, which every UAV applies to reach the same outcome without negotiation. Communication of this kind keeps the team consistent while links are up, and LLM reasoning provides the knowledge that no teammate holds and takes the place of messages during link outages.

\subsection{Knowledge Augmentation via LLM Reasoning}
\label{sec:method_reasoning}

\textbf{Belief Formation beyond Received Messages.} Fig.~\ref{fig:methodology} (bottom left) shows the beliefs that the LLM forms for the blanks that messages leave open, which concern silent teammates and the environment. The LLM forms these beliefs from the mission brief sent through the ground station (Fig.~\ref{fig:overview}), the last message of each teammate, and the common sense that the LLM acquired during pretraining. The LLM runs onboard, since a link outage also cuts off any remote server, and is consulted only when an action ends or a message arrives. Some beliefs, such as the areas most likely to hold missing people, concern knowledge that no teammate holds, so LLM reasoning contributes to decisions at every level of communication availability. Each belief is written in the vocabulary of the tree, such as \texttt{search(slope)} for a silent teammate, and enters the decision only through a blank, where it ranks the permitted options or sets one aside for a time. Fig.~\ref{fig:prompt} shows the prompt of such a query, in which the planner asks only about the nodes of the areas that it plans to search next, and the LLM answers each node from the evidence at hand or leaves it unknown. A message replaces any belief about the same teammate, and a belief lapses after a set time, which returns the options that it set aside. The LLM thus acts as a second provider of knowledge for the task tree.

\textbf{Contextual Reasoning under Limited Communication.} Fig.~\ref{fig:timeline} (middle and right) follows the same UAV through a link outage and the reconnection after it, with LLM reasoning in place of the blocked messages. Messages and beliefs fill the same blanks, so the planner continues without any change of mode. Before the link outage, the UAV on the ridge receives \texttt{detected(P1)}, and during the outage, the teammate on the trail turns toward P1, a change whose claim never reaches the UAV. Its LLM reasoning, based on the detection, the last reported positions of the teammates, and the confirmation task that a detection creates, concludes that the teammate on the slope tracks P1 and that the teammate on the trail, the closest to P1, has gone to confirm it. The UAV therefore takes over the trail once the ridge is searched, instead of hovering or returning home as a lost-link default would, or avoiding the trail as its last messages would suggest. After reconnection, the repeated claims confirm the belief about the teammate on the trail and correct the belief about the teammate on the slope, which has stopped tracking P1 and resumed its search, and the plan of the UAV stays unchanged. The level of the tree at which UAVs communicate sets the balance between the two sources. A claim such as \texttt{claim(trail)} announces a whole search in one message, whereas reporting every action of that search would take many messages but leave the receiver little to reason about. For each UAV, communication and reasoning are thus interchangeable sources of knowledge, and the state of its links determines the source on which it relies.

\begin{figure}[t]
    \centering
    \begin{tcolorbox}[enhanced, colback=white!97!gray, colframe=black!70, boxrule=0.5pt, arc=1pt, left=5pt, right=5pt, top=4pt, bottom=4pt, middle=4pt, segmentation style={black!40, dashed}]
\begin{lstlisting}[language=systemprompt, breakindent=4em, escapeinside={(*}{*)}]
(*\pinput{drone\_state}*)

AREAS NOT KNOWN TO BE SEARCHED:
  Area (*\pinput{area}*): (*\pinput{rounds}*) rounds away, sweep (*\pinput{rounds}*) rounds, likelihood (*\pinput{p}*)%
SEARCHED: (*\pinput{areas}*)

TEAMMATES:
  Agent (*\pinput{teammate}*): last message (*\pinput{rounds}*) rounds ago (silent since): heading to area (*\pinput{area}*)
  Agent (*\pinput{teammate}*): silent; nothing heard since round 0, when all drones were at the base
(*\pinput{earlier\_reasoning}*)

TASK PLANNER QUESTIONS: (*\pnode{cover\_}\pvar{A}*), (*\pnode{cover\_}\pvar{B}*), (*\pnode{cover\_}\pvar{C}*)
\end{lstlisting}
    \tcblower
\begin{lstlisting}[language=systemprompt, escapeinside={(*}{*)}]
{
 "reason": (*\pinput{text}*),
 "beliefs": {
   "(*\pnode{cover\_}\pvar{A}*)": {
     "answer": "already_searched" | "teammate_heading_there"
               | "open" | "unknown",
     "teammates": [(*\pinput{drone\_ids}*)]},
   "(*\pnode{cover\_}\pvar{B}*)": {...},
   "(*\pnode{cover\_}\pvar{C}*)": {...}}
}
\end{lstlisting}
    \end{tcolorbox}
    \vspace{-5pt}
    \caption{\textbf{Prompt for LLM reasoning about the nodes of the task tree.} During link outages, the planner poses questions on the nodes of the next areas in its plan, and constrained decoding confines each response to the values that the codebook defines for the node.}
    \label{fig:prompt}
\end{figure}

\begin{figure*}[t]
    \centering
    \includegraphics[width=\linewidth]{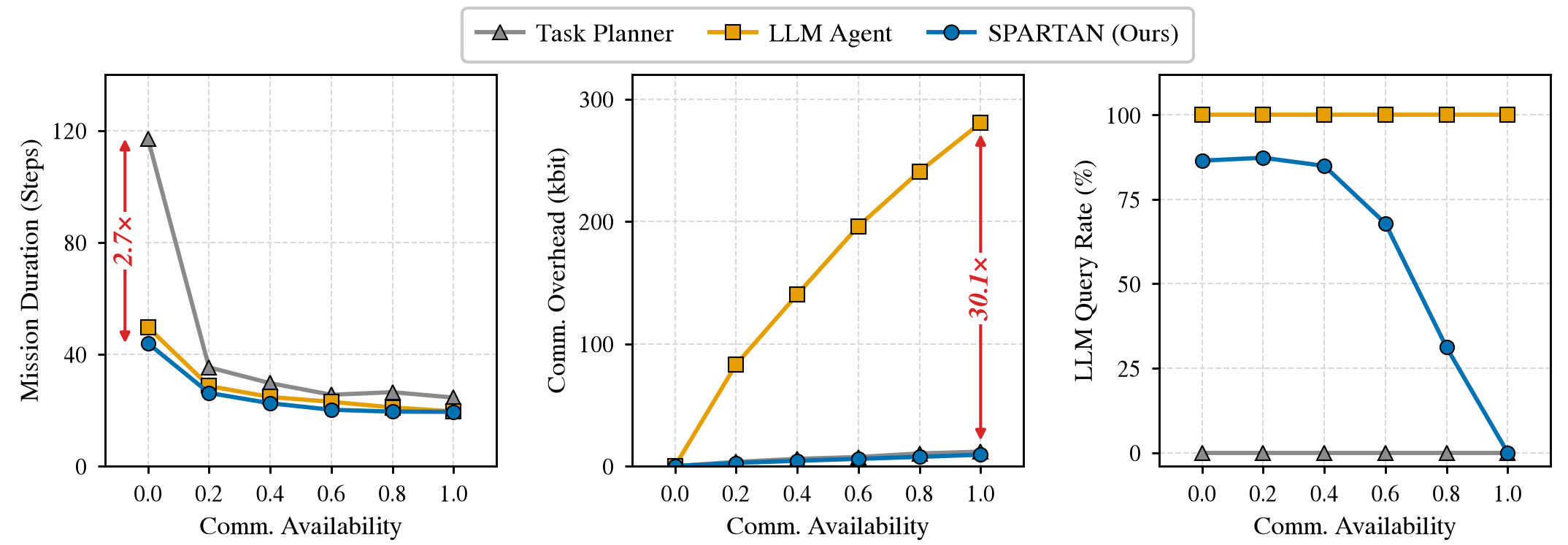}
    \vspace{-15pt}
    \caption{\textbf{Multi-UAV search and rescue across levels of communication availability.} SPARTAN completes the mission in the shortest time at every level of availability, exchanges task messages 30 times shorter than the natural-language messages of the LLM agent, and consults the LLM less often at higher communication availability.}
    \label{fig:case_study}
\end{figure*}

\section{Case Study: Multi-UAV Search and Rescue}
\label{sec:case_study}

\textbf{Mission Setup and Baselines.} We evaluate SPARTAN in a simulated mission in which five UAVs take off from a ground station to find a missing person in one of twelve areas, such as trails, streams, ridges, and forests. The location of the person follows one of five lost-person profiles (e.g., an injured hiker who waits near the path or a frightened child who shelters in the forest), which reach the team only through a mission brief from the operator. Time advances in steps, each the time to fly 100~m, and a full battery lasts 60 steps, after which a UAV away from the ground station is lost. Each link between two UAVs alternates between connected and disconnected, and we call the fraction of time that it is connected the communication availability. We evaluate each method over 100 missions at each of six levels of availability from 0 to 1. While connected, two UAVs exchange 22-bit task messages that carry the claimed area, the status, and the areas known to be searched. SPARTAN queries the LLM of each UAV (Gemma 4 26B-A4B) once at launch to rank the areas from the brief, and in flight to reason about silent teammates for the next areas of its plan. We compare SPARTAN with a task planner that shares its task tree, constraints, and messages but treats every area as equally likely, and with an LLM agent that chooses every area itself from the same brief and messages.

\textbf{Mission Duration across Communication Availability.} Fig.~\ref{fig:case_study} (left) shows that without links, the task planner takes 2.7 times as long as SPARTAN, since every UAV holds the same knowledge and ranks the areas the same way, so the five UAVs pick the same areas and repeat each other's sweeps, which account for most of their search time. LLM reasoning shortens the mission in two ways, as the brief directs the search to the areas that fit the profile, and the beliefs about silent teammates spread the UAVs across those areas. At full communication availability, SPARTAN still completes the mission in 21\% less time than the task planner, owing to the mission brief, which no message replaces. The LLM agent uses the same common sense and also completes the mission faster than the task planner. LLM reasoning therefore substitutes for messages during link outages and supplies knowledge about the environment that communication cannot provide at any level of availability.

\textbf{Communication Overhead and LLM Reasoning.} Fig.~\ref{fig:case_study} (middle) shows that the LLM agent transmits 30.1 times the data of SPARTAN at full communication availability. SPARTAN and the task planner exchange 22-bit task messages, because the shared task tree fixes in advance the values that each field of a message can take, so naming one of the 12 areas requires only 4 bits, whereas natural language requires 8 bits per letter of its name. The natural-language messages of the LLM agent average 660 bits. Fig.~\ref{fig:case_study} (right) shows the share of decisions at which a UAV queries its LLM in flight, which decreases for SPARTAN from 86\% at zero availability to 0\% at full availability, since its planner consults the LLM only about silent teammates, whereas the LLM agent queries its LLM at every decision. The LLM agent also loses four UAVs to depleted batteries over 600 missions, whereas SPARTAN, whose planner admits a search only if the battery also covers the return flight, loses none. Communication and LLM reasoning thus serve as interchangeable sources of knowledge in SPARTAN, with the communication overhead of a task planner and without any constraint violation.

\section{Future Research Directions}
\label{sec:future}

This paper organizes the planning, reasoning, and coordination of a UAV team around a task tree built from expert knowledge before launch, which keeps a small team coordinated across link outages within a single mission. Carrying this principle to missions that experts cannot fully anticipate and to teams that operate at larger scales in space and time opens two broad research directions.

\subsection{Adaptation beyond Expert Knowledge}
\label{sec:future_adaptation}

\textit{End-to-end agentic generation of task trees:} LLM agents open the prospect of turning a mission request into a deployable task tree on their own, retrieving the regulations and airspace notices that govern the mission area, reasoning about the nature of the mission, and querying the hardware attributes of each UAV before generating the tree. Such generation goes beyond processing a given document into a planning domain~\cite{oswald2024large}, as regulations vary with the location and date of the mission and carry exceptions and cross references, while the decomposition of the same task depends on the nature of the mission. The generated tree also carries more weight than any single plan, as a constraint missing from the tree is missing from every plan, and the granularity of its tasks sets the codebook of the team. Realizing this prospect calls for agents that trace each constraint to the clause of the regulation behind it, libraries of verified subtrees that agents compose and adapt across missions, and evaluation of each generated tree in simulated missions before deployment. Experts would then review only the decisions that agents flag.

\textit{From static expert trees to self-evolving trees:} A task tree covers only the situations that its authors anticipate, whereas an LLM that writes actions directly~\cite{yuan2026next} can respond to emergencies that no procedure foresees. Self-evolving trees offer a middle path, staying compact at launch and growing during the mission as new tasks and constraints arise (e.g., delivering a first-aid kit to an injured hiker). Key ingredients include LLMs that draft missing decompositions and constraints in the vocabulary of the tree~\cite{munoz2025chathtn}, verification that admits a new branch only if every action satisfies the constraints already in the tree, and protocols that spread accepted branches through a team with intermittent links. Together, these ingredients would bring the flexibility of LLMs to unseen situations while keeping every action within the constraints.

\subsection{Scaling across Space and Time}
\label{sec:future_scale}

\textit{From small teams to hundreds of UAVs:} Most demonstrations of collaborative autonomy involve a handful of agents~\cite{yuan2026large}, whereas wide-area missions, such as wildfire monitoring, may require hundreds of UAVs. At this scale, no UAV can reason about every teammate, and no link budget can carry every claim to every member. The task tree suggests a way to localize both, since two UAVs need to coordinate only when their tasks compete for the same blank, and the resulting coordination graph confines reasoning and communication to the teammates that matter. Teammates share the same tree and LLM, so a UAV could further omit the claims that its teammates would reach through their own reasoning. Hierarchical teams can extend this locality, with subteams that share a branch of the tree, coordinate internally at the level of actions, and exchange only task-level messages with other subteams. Research on such structures could keep the burden on each UAV proportional to the number of teammates whose tasks interact with its own rather than to the size of the team.

\textit{From single sorties to persistent missions:} Search, monitoring, and relief missions can last for days, with UAVs leaving to recharge and fresh ones taking their place. Over such horizons, the task tree keeps its structure while its state keeps changing, as areas already searched may need another search. Persistent missions therefore call for memory at two levels, inside the LLM and inside the task tree. The LLM needs memory that summarizes and forgets mission history without losing the facts that still matter, for which the tree offers a natural index, with each node holding the history of its own task. The tree in turn needs state that ages, handovers that bring a fresh UAV up to date in a few messages, and merge procedures that reconcile the copies held by teammates after long outages.

\section{Conclusion}
\label{sec:conclusion}

This paper examined collaborative autonomy under limited communication through three capabilities, namely planning, reasoning, and coordination, and proposed SPARTAN, which integrates LLM reasoning into hierarchical task planning to supply the missing information about teammates and the environment. The LLM reasons about the mission context to refine decisions at every level of communication availability and about the division of labor among teammates to substitute for messages during link outages, whereas task-level messages of a few tens of bits convey exact knowledge whenever links are available. Each UAV can thus treat communication and LLM reasoning as interchangeable sources of knowledge, while the planner keeps every action within the constraints. Looking ahead, task trees that LLM agents generate before launch and evolve during the mission can extend collaborative autonomy beyond expert knowledge, and coordination among hundreds of UAVs over missions lasting days can scale it across space and time. Ultimately, LLM reasoning within planning would allow autonomous teams to remain collaborative wherever communication is intermittent, from remote wilderness to disaster-stricken areas.

\bibliographystyle{IEEEtran}
\small\bibliography{reference}

\vspace{-0.4in}

\begin{IEEEbiographynophoto}
{Liangqi Yuan}
is pursuing the Ph.D. degree in ECE with Purdue University.
\end{IEEEbiographynophoto}

\vspace{-0.4in}

\begin{IEEEbiographynophoto}
{Jonah McFadden}
is an undergraduate student with Purdue University.
\end{IEEEbiographynophoto}

\vspace{-0.4in}

\begin{IEEEbiographynophoto}
{Stanislav Ponomarev}
is an Associate Director of Research with RTX BBN Technologies.
\end{IEEEbiographynophoto}

\vspace{-0.4in}

\begin{IEEEbiographynophoto}
{Christopher G. Brinton}
is the Elmore Associate Professor of ECE with Purdue University.
\end{IEEEbiographynophoto}

\end{document}